\documentclass{aa}  

\usepackage{graphicx}
\usepackage{txfonts}
\usepackage{lipsum}
\usepackage{subcaption}         
\usepackage{lscape}             
\usepackage{placeins}           
                                
\usepackage{hyperref}
\hypersetup{
	colorlinks=true,
	citecolor=blue,
}

\usepackage{multirow}
\defcitealias{2021ApJ...916L...5V}{VLR21}
\usepackage{xcolor}

\begin{document}

   \title{Universal correlations for supernova explosions of single and binary-stripped stars}


%

   \author{Kanji Mori\inst{1}\fnmsep\thanks{Corresponding author: kanji.mori.astro@outlook.com}
        \and Fabian R.N. Schneider\inst{2,3}
        \and Takashi J. Moriya\inst{4,5,6,7}
        \and Ryotaro Chiba\inst{5,6}
        \and Andris Dorozsmai\inst{5}
        \and Qiliang Fang\inst{5}
        \and Gemma González-Torà\inst{3}
        \and Ryota Hatami\inst{5,6}
        \and Joris Josiek\inst{3}
        \and Hiroki Nagakura\inst{5,6}      
        \and Andreas Sander\inst{3}
        \and Shunsuke Sasaki\inst{5}
        \and Koh Takahashi\inst{5,6}
        \and Tomoya Takiwaki\inst{5,6}
        \and Nozomu Tominaga\inst{5,6}
        \and Kei Kotake\inst{8}
        \and Shunsaku Horiuchi\inst{9,10,11}
        }

   \institute{Department of Physics, Faculty of Science and Technology, Keio University, 3-14-1 Hiyoshi, Kohoku-ku, Yokohama, Kanagawa 223-8522, Japan
   \and Heidelberg Institute for Theoretical Studies, Schloss-Wolfsbrunnenweg 35, 69118 Heidelberg, Germany
   \and Zentrum für Astronomie, Astronomisches Rechen-Institut (ZAH/ARI), Heidelberg University, Mönchhofstr. 12-14, 69120 Heidelberg, Germany
   \and Department of Astronomy, Graduate School of Science, The University of Tokyo, 7-3-1 Hongo, Bunkyo, Tokyo 113-0033, Japan
   \and National Astronomical Observatory of Japan, 2-21-1 Osawa, Mitaka, Tokyo 181-8588, Japan
   \and Astronomical Science Program, Graduate Institute for Advanced Studies, SOKENDAI, 2-21-1 Osawa, Mitaka, Tokyo 181-8588, Japan
   \and School of Physics and Astronomy, Monash University, Clayton, VIC 3800, Australia
   \and Department of Applied Physics, Faculty of Science, Fukuoka University, 8-19-1 Nanakuma, Jonan-ku, Fukuoka 814-0180, Japan
   \and Department of Physics, School of Science, Institute of Science Tokyo,
2-12-1 Ookayama, Meguro-ku, Tokyo 152-8551, Japan
\and Center for Neutrino Physics, Department of Physics, Virginia Tech, Blacksburg, Virginia 24061, USA
\and Kavli IPMU (WPI), UTIAS, The University of Tokyo, Kashiwa, Chiba 277-8583, Japan}
   \date{Received September 30, 20XX}

 
  \abstract
   {}
   {Recent surveys of massive stars ($M_{\mathrm{ini}}\gtrsim8\,M_{\odot}$) have revealed that the majority of these stars form binary systems. We investigate the nature of supernova explosions of stars that have experienced binary mass exchange.} 
   {We perform two-dimensional neutrino-radiation hydrodynamic simulations for the core collapse of single and binary-stripped stars. We select stars with initial masses of 13--65$M_\odot$ and simulate the core collapse of eight models for single stars and nine models for binary-stripped stars.}
   {We find universal correlations applicable to both single and binary stars, between the compactness parameter of the progenitor star and explosion outcomes such as the explosion energy,  the neutron star mass, and the neutrino signals. This universality originates from a correlation between the compactness parameter and the mass accretion rate,  which holds for both single and binary-stripped stars. In addition, we present a fitting formula for the neutron star mass as a function of the compactness parameter and the carbon-oxygen core mass of the progenitors.}
   {
Binary evolution primarily changes the mapping 
among initial mass, CO core mass, and pre-supernova structure, whereas the mapping from core structure to the properties of a successful explosion is largely shared by single and binary-stripped stars. Our relations provide a unified way to estimate remnant and neutrino properties from progenitor models without dedicated multidimensional simulations. Longer simulations are required to determine asymptotic explosion energies and the final fate of the highest-compactness models.}


   \maketitle

\nolinenumbers
\section{Introduction}

Recent spectroscopic surveys of massive stars ($M_{\mathrm{ini}}\gtrsim8\,M_{\odot}$) have revealed that $\sim70$\% of O-type stars reside in binary systems \citep{2012Sci...337..444S,2014ApJS..213...34K,2015A&A...580A..93D,2016ApJ...817..113L,2019A&A...626A..50D,2021A&A...652A..70B,2022A&A...658A..69B,2023A&A...672A..22B,2023MNRAS.521.4473C}. The structure and evolution of a star 
can be significantly affected by binarity \cite[e.g.][]{2024ARA&A..62...21M}.  The details of the binary interaction are complicated and dependent on many parameters such as the stellar mass and the orbital separation. For example, if a star is stripped of its envelope by its companion, the star can become a progenitor of Type Ib/c supernovae \citep{1999A&A...350..148W,2001NewA....6..457B,2004ApJ...612.1044P,2010ApJ...725..940Y,2015MNRAS.451.2123T,2015MNRAS.454.3073S,2019ApJ...878...49W,2020A&A...637A...6L,2020ApJ...890...51E,2021A&A...645A...5S,2023ApJ...950L...9S}. On the other hand, a star that accretes mass from the companion can end its life as a Type II supernova \citep{1977A&A....54..539K,1977PASJ...29..249N,2007MNRAS.376...61D,2024A&A...686A..45S,2025A&A...700A.253S}. In addition, it has been argued that the progenitor of SN~1987A was a product of a stellar merger \citep{1990A&A...227L...9P,1991Natur.354...43P,2007Sci...315.1103M,2009MNRAS.399..515M,2017MNRAS.469.4649M,2018MNRAS.473L.101U,2025A&A...700A.253S}. These evolution scenarios motivate us to investigate the nature of core-collapse supernova explosions of stars in binary systems to understand the diversity of supernovae.

Another motivation to study core-collapse supernovae in binaries comes from recent observations of gravitational waves (GWs) of binary black hole (BH) mergers \citep{2026arXiv260527226T,2026arXiv260527225T}, which indicate the presence of peaks at the chirp masses of 8, 14, and $27M_\odot$ in the stellar-mass BH mass function (BHMF). Based on the latest GW transient catalog,  \citet{2026arXiv260722011G} reported on the three sub-populations of binary BH mergers that are expected from bimodal BH mass models in \citet{2023ApJ...950L...9S}. This data-driven discovery is consistent with population synthesis predictions in \citet{2025arXiv251007573W}. There is also a hint of a mass gap at the chirp mass of 10--$12M_\odot$ \citep{2021ApJ...913L..19T,2022ApJ...928..155T,2025ApJ...995..177T}.   Since mass transfer alters the stellar masses and structures in binary systems, understanding what kind of binary-stripped stars leave BH binary with what masses after their explosions is indispensable for elucidating the astrophysics underlying these peaks and gaps in the BHMF.

In this study, we focus on binary-stripped stars, whose envelopes were stripped off by  their companion stars. Multi-dimensional simulations for supernova explosions of single stars driven by the so-called neutrino mechanism have been performed by many authors \citep[e.g.,][]{2011ApJ...738..165S,2014ApJ...786...83T,2015ApJ...807L..31L,2015ApJ...808L..42M,2015ApJ...801L..24M,2015PASJ...67..107N,2025MNRAS.536..280N,2016ApJ...825....6S,2016ApJ...817...72P,2019JPhG...46a4001P,2017MNRAS.472..491M,2018ApJ...865...81O,2018ApJ...854..136N,2018ApJ...855L...3O,2020MNRAS.491.2715B,2024ApJ...964L..16B,2020ApJ...896..102K,2021ApJ...915...28B,2023ApJ...954..114W}\footnote{see \citet{kotake26} for a recent review including a variety of the non-standard explosion scenarios (e.g., \citet{tobias18,mori25}) with the GW predictions.}, whereas models for collapsing binary-stripped stars are still rare. 

\citet{2021A&A...645A...5S,2023ApJ...950L...9S} investigated explosion properties of binary-stripped stars using a semi-analytic supernova model \citep{2016MNRAS.460..742M}. They pointed out that BHs formed by binary-stripped stars with a high compactness can explain the mass gap in the BHMF. Recently, \citet{2026arXiv261033954P} performed spherically-symmetric supernova simulations to investigate the explodability and nucleosynthetic yields of the binary-stripped progenitors modeled by \citet{2023ApJ...948..111F}. Their simulations, however, rely on the PUSH prescription \citep{2015ApJ...806..275P}, which artificially enhances neutrino heating to facilitate shock revival. Predictions of which progenitors explode and what those explosions produce are therefore dependent on the adopted heating prescription. Beyond the phenomenological prescriptions, neutrino-radiation hydrodynamic simulations for binary-stripped progenitors were performed in 
\citet{2018MNRAS.481.3305S}, \citet{2018MNRAS.479.3675M,2019MNRAS.484.3307M} and \citet[][hereafter VLR21]{2021ApJ...916L...5V}.
\citet{2018MNRAS.481.3305S} employed helium-star models as initial conditions, assuming that binary interaction had removed the stellar envelope. \citet{2018MNRAS.479.3675M,2019MNRAS.484.3307M}, in contrast, adopted the progenitor models of \citet{2015MNRAS.451.2123T}, which evolve binary systems initially consisting of a helium star and a neutron star and ultimately produce ultra-stripped stars.
\citetalias{2021ApJ...916L...5V} used the progenitor models of \citet{2021A&A...656A..58L}, which account for the stable Case B mass transfer (see Section \ref{sec:progenitor}) between non-degenerate massive stars. \citetalias{2021ApJ...916L...5V} found that binary-stripped stars tend to show smaller compactness parameters and are more explodable than single stars of the same initial mass.  As a complementary work of \citetalias{2021ApJ...916L...5V}, our study develops supernova models for single and binary-stripped progenitors provided by \citet{2021A&A...645A...5S,2023ApJ...950L...9S}.

This paper is organized as follows. We describe the progenitor models we adopted in Section \ref{sec:progenitor} and show the results of our neutrino-radiation hydrodynamic simulations and the physical correlations between the compactness parameter and the explosion properties in Section \ref{sec:sim}. In Section \ref{sec:conclusions}, we discuss implications of the results and future prospects.

\section{Progenitor models}
\label{sec:progenitor}
In this study, we adopt non-rotating single and binary-stripped progenitor models developed in \citet{2021A&A...645A...5S,2023ApJ...950L...9S}\footnote{The progenitor structures are available at \url{https://doi.org/10.5281/zenodo.14959596}.} as the initial conditions for hydrodynamic simulations. They utilized the Modules for Experiments in Stellar Astrophysics \citep[MESA,][]{Paxton2011,Paxton2013,Paxton2015,Paxton2018,Paxton2019}  in revision 10398 to evolve the stellar models. The metallicity is fixed to the Solar value \citep{2009ARA&A..47..481A}.

Mass transfer between the stars in a binary is classified into several cases \cite[e.g.][]{1967ZA.....65..251K}, depending on the orbital separation. If the binary system is close enough,  the Roche lobe is filled and mass transfer sets in during the hydrogen burning phase of the donor. This is called Case A mass transfer. If the system is wider, Case B mass transfer can start during the rapid expansion of the donor after the hydrogen burning phase. Even if the system is wider than the cases above, Case C mass transfer can start after the donor has started the helium burning phase. Furthermore, the two stars can merge in some cases \citep[e.g.][]{2024A&A...682A.169H}, although simulations for supernova explosions of accretors and mergers are beyond the scope of this work.

In  \citet{2021A&A...645A...5S}, they removed the hydrogen-rich envelope at evolutionary phases that correspond to each case to take into account mass transfer from the donor, and followed the stellar evolution until the core-collapse. During the stellar evolution, the effect of stellar rotation is not considered. They evolved 32 single stars of initial masses 11--$75M_\odot$ and 102 binary-stripped stars of 15--$100M_\odot$ in total. In this study, we select models of eight single stars and nine early Case B binary-stripped stars\footnote{Case B mass transfer is often divided into early and late Case B. In this study, we focus on early Case B mass transfer, which happens shortly after the
star leaves the main sequence.} developed in \citet{2021A&A...645A...5S,2023ApJ...950L...9S} as progenitors for supernova simulations.  We focus on Case B mass transfer because of the large increase in the stellar radius after the core hydrogen exhaustion  leading to the Roche-lobe overflow. While Case C mass transfer does not significantly affect the core structure \cite[e.g.][]{2021A&A...645A...5S}, it would be worthwhile to investigate Case A in a future study because it can largely reduce the core mass of the donor. The selected sample covers a wide range of initial stellar masses of 13--$40M_\odot$. In particular, it includes two stars at the compactness peak, which are thought to be more likely to leave BHs after their explosions and are of interest in the context of the BHMF. In addition, we develop a model with the initial mass of $65M_\odot$ to discuss a BH-forming core-collapse event (see Appendix \ref{65M}).

   \begin{figure}
        \centering
        \includegraphics[width=\hsize]{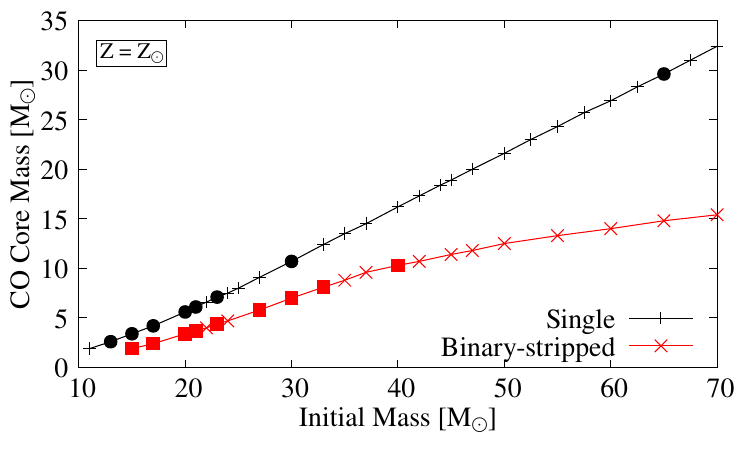}
                
        \caption{The CO core mass $M_\mathrm{CO}$  as a function of the initial mass. The black line is for the single stars and the red line is for the Case B binary-stripped stars. The filled symbols indicate the models selected as the initial condition of our simulations.}
        \label{CO}%
    \end{figure}

       \begin{figure}
        \centering
        \includegraphics[width=\hsize]{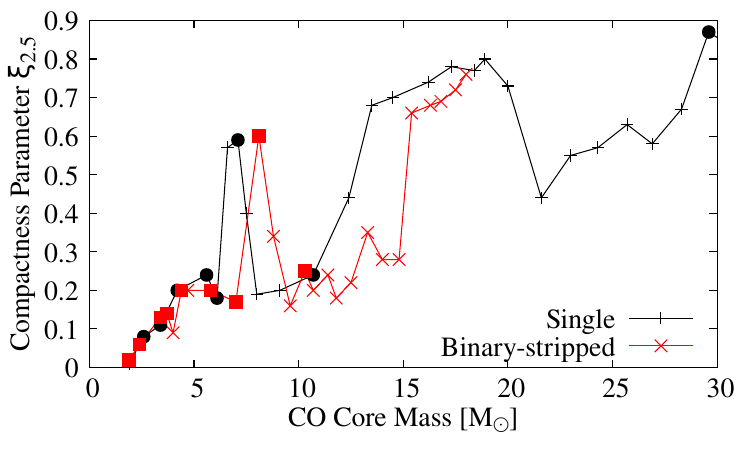}
         \includegraphics[width=\hsize]{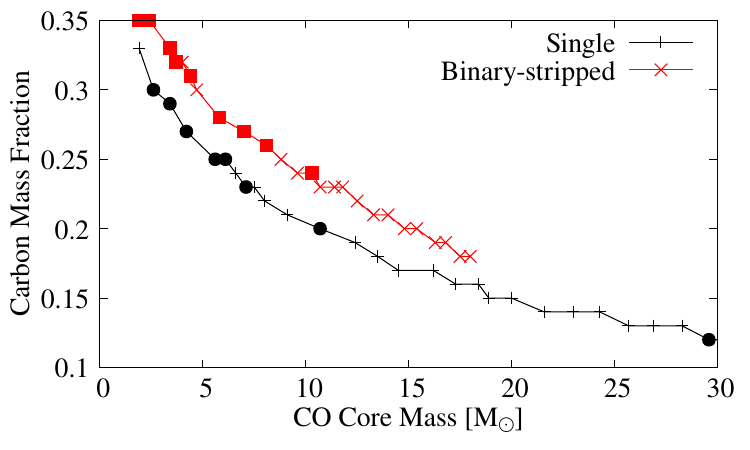}
        \caption{The compactness parameter $\xi_{2.5}$ and the carbon mass fraction $X_\mathrm{C}$ as a function of the CO core mass. The black line is for the single stars and the red line is for the Case B binary-stripped stars.  The filled symbols indicate the models selected as the initial condition of our simulations.}
        \label{xi}%
    \end{figure}

 Figure \ref{CO} shows the carbon-oxygen (CO) core mass $M_\mathrm{CO}$ as a function of the initial mass for the pre-supernova models in \citet{2021A&A...645A...5S,2023ApJ...950L...9S}. In both single and binary-stripped models, stars with a higher initial mass have a heavier core. However, because of mass transfer, binary-stripped stars have a lighter CO core than single stars of the same initial mass. Systematic studies of stellar evolution have suggested that the CO core mass is one of the most important parameters that determine the structure of the star at the onset of collapse \citep[e.g.,][]{2020MNRAS.499.2803P,2020ApJ...890...43C,2023ApJ...945...19T}. The figure also shows the carbon mass ratio $X_\mathrm{C}$ in the CO core, which is another parameter that characterizes the core structure \citep[e.g.][]{2025A&A...695A..71L}. The carbon fraction in binary-stripped stars is systematically larger than the one in single stars. Fig.~\ref{CO} indicates that single and binary-stripped stars with the same initial mass can result in different pre-supernova core structures. 

In order to parametrize the structure of supernova progenitors, the compactness parameter \citep{2011ApJ...730...70O}
\begin{equation}
    \xi_{M}=\frac{M/M_\odot}{R(M)/1000\,\mathrm{km}},\label{xi_2.5}
\end{equation} 
is often introduced, where $M$ is the mass coordinate at which we evaluate $\xi_M$ and  $R(M)$ is the radius at which the mass coordinate is $M$. Fig.~\ref{xi} shows $\xi_{2.5}=\xi_{M=2.5M_\odot}$ as a function of the CO core mass. One can find that the compactness parameter is a non-monotonic function of the CO core mass, and consequently, of the stellar initial mass. We can find that stars with $M_\mathrm{CO}\sim6$--$9M_\odot$ show high compactness parameters of $\xi_{2.5}\sim0.6$. These compactness peaks originate from outward migration of carbon and neon burning fronts during stellar evolution, as discussed in \cite{2014ApJ...783...10S,2021A&A...645A...5S,2025A&A...695A..71L}. It is also notable that the compactness peak appears at a higher $M_\mathrm{CO}$ when the star is a Case B binary-stripped star. This difference between single and binary-stripped stars is attributed to a larger carbon fraction, $X_\mathrm{C}$, in the CO core in binary-stripped stars \citep[e.g.][]{1996ApJ...457..834T,1999A&A...350..148W,2001NewA....6..457B,2004ApJ...612.1044P,2019ApJ...878...49W,2020ApJ...890...51E,2020MNRAS.499.2803P,2021A&A...645A...5S,2023ApJ...950L...9S,2021A&A...656A..58L}. In fact, as shown in Fig.~\ref{xi}, $X_\mathrm{C}$ for binary-stripped stars is larger than the one for single stars with the same CO core mass.

       \begin{figure}
        \centering
        \includegraphics[width=\hsize]{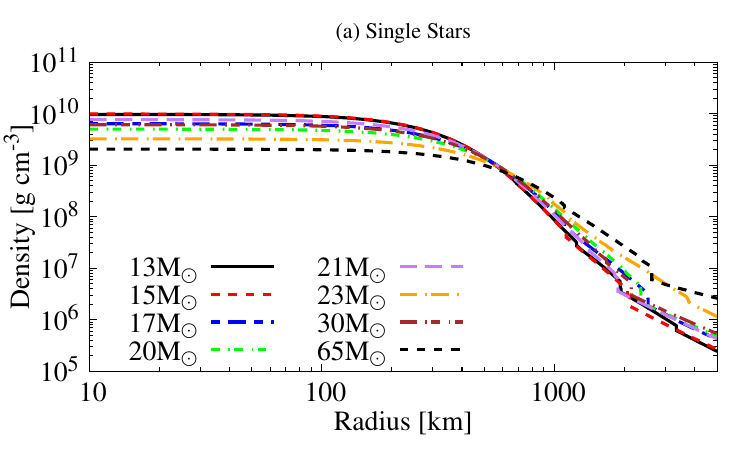}
         \includegraphics[width=\hsize]{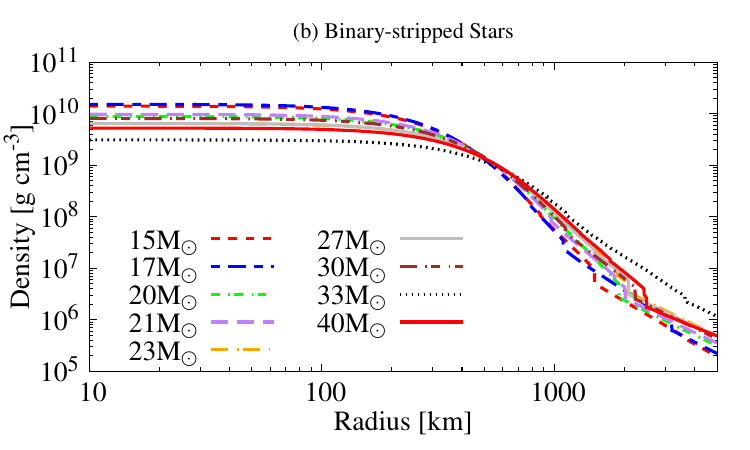}
        \caption{The density profile for (a) single and (b) binary-stripped progenitor models.}
        \label{rho}%
    \end{figure}

Figure \ref{rho} shows the density profile for each progenitor model. One can find that the profile is not simply correlated with the initial stellar mass. Instead, it correlates more closely with the compactness parameter. For example, in the $23M_\odot$ and $65M_\odot$ single star models and the $33M_\odot$ binary-stripped star model, which have high compactness parameters of $\xi_{2.5}>0.4$, the density declines more slowly with radius than in the other models. It is also notable that there is a sharp density drop at a radius $r>1000$\,km in every model, which is caused by the silicon-oxygen interface. It has been pointed out that this interface can help the shock revival because the mass accretion rate decreases when the interface reaches the stalled shock \citep{2018MNRAS.477.3091V,Boccioli2023}.

Recent studies \citep{2023ApJ...950L...9S,2023ApJ...945...19T,2025A&A...700A..20M,2026PASJ...78.1336W} investigated supernova explodability based on the semi-analytic prescription \citep{2016MNRAS.460..742M}. Their models show that the compactness parameter is a useful proxy for explodability. If the stars at the compactness peak form a BH, they can be an origin of the mass gap in the BHMF. However, neutrino-radiation hydrodynamic simulations are required to assess the outcome of  the semi-analytic models and the quality of the compactness parameter as a proxy for explodability \citep{2014MNRAS.445L..99H}. In fact, the simple correlation between the compactness parameter and explodability is questioned by recent multi-dimensional simulations \citep{2020MNRAS.491.2715B,2022MNRAS.517..543W}. Motivated by the different results from the semi-analytic models and multi-dimensional models, we perform two-dimensional simulations to investigate the relationship between the compactness parameter and the core-collapse outcome.

   \begin{figure}
        \centering
        \includegraphics[width=\hsize]{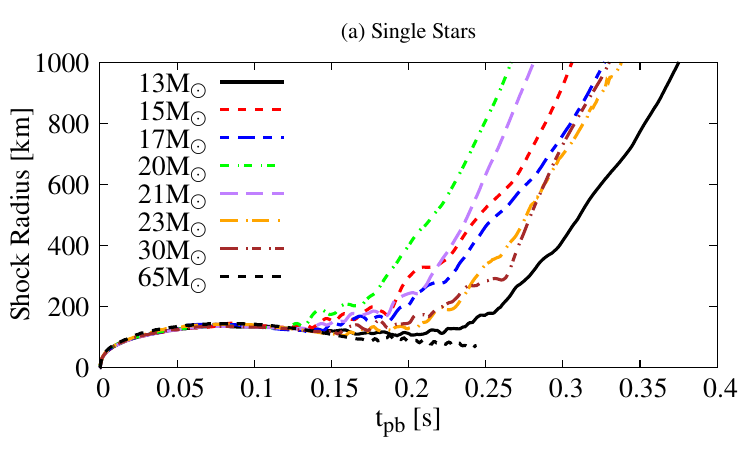}
        \includegraphics[width=\hsize]{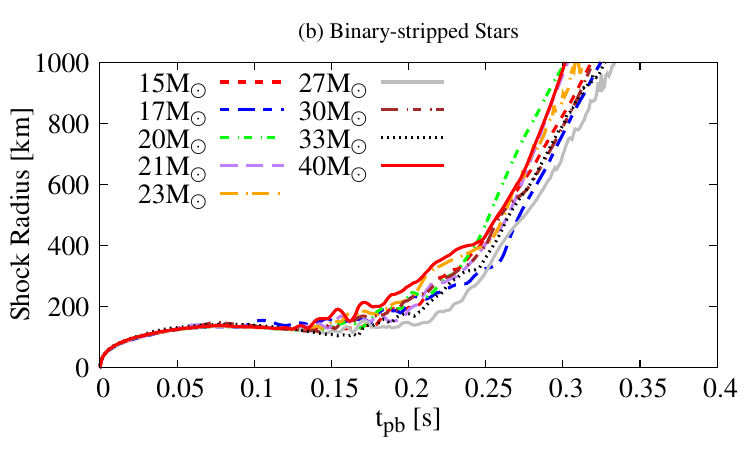}
        \caption{The radius of the bounce shock as a function of the post-bounce time $t_\mathrm{pb}$ for (a) single and (b) binary-stripped stars.}
        \label{rsh}%
    \end{figure}

\section{Supernova simulations}
\label{sec:sim}
\begin{table*}[]
\centering
\begin{tabular}{l|rrcrrrrr}
Models & $M_\mathrm{ini}$ [$M_\odot$] &
$M_\mathrm{CO}$ [$M_\odot$] &  $\xi_{2.5}$ &$t_{400}$\,[ms]&$t_{2000}$\,[ms]& $E_\mathrm{diag}$ [$10^{51}$\,erg] & $M_\mathrm{PNS}$ [$M_\odot$]  &$\dot{M}$ [$M_\odot$\,s$^{-1}$] \\ \hline 
\multirow{7}{*}{Single}&13 & 2.6                                                         & 0.08 &298&467& 0.133                                                                         & 1.68  &0.10                                                              \\
&15 & 3.4                                                          & 0.11 &232&378& 0.162                                                                         & 1.64 &0.07                                                                             \\ 
&17 & 4.2                                                         & 0.20 &241&401& 0.369                                                                         & 1.77 &0.18                                                              \\
&20 & 5.6                                                           & 0.24 &201&332& 0.537                                                                         & 1.81  &0.17         \\
&21& 6.1                                                           & 0.18 &228&366& 0.206                                                                         & 1.70 &0.16     \\

&23 & 7.1                                                         & 0.59 &265&406& 1.220                                                                          & 2.10 &0.55                                                                \\

&30 & 10.7                                                      & 0.24 &271&423 &0.147                                                                         & 1.79  &0.06     \\ 

&65 & 29.6                                                      & 0.87 & -- & -- & 0                                                                       & $>2.34$  & --     \\ 

\hline

\multirow{8}{*}{Binary-stripped}&15 & 1.9                                                        & 0.02 &246&410& 0.101                                                                         & 1.55  & 0.16      \\
&17 & 2.4                                                          & 0.06 & 264&422&0.156                                                                         & 1.57   &0.14                                                                                      \\ 
&20 & 3.4                                                         & 0.13&244&391 & 0.140                                                                         & 1.66   & 0.10                                                              \\

&21& 3.7                                                          & 0.14 &250&378& 0.167                                                                         & 1.65 &0.10                                                                \\ 

&23 & 4.4                                                          & 0.20 &249&421& 0.260                                                                         & 1.75&0.16                                                                 \\
&27 & 5.8                                                          & 0.20 &260&430& 0.150                                                                         & 1.76 & 0.09                                                                 \\ 
&30 & 7.0                                                           & 0.17 &250 &396&0.270                                                                   & 1.70 &0.09                                                                      \\
&33 & 8.1                                                        & 0.60 &256&408& 1.040                                                                          & 2.09   & 0.50   \\
&40 & 10.3 & 0.24 & 240 & 364 & 0.451 &  1.81 & 0.06
\end{tabular}
\caption{The supernova models developed in this study. The values for the initial mass $M_\mathrm{ini}$, the CO core mass $M_\mathrm{CO}$, and the compactness parameter $\xi_{2.5}$ of the progenitors are taken from \citet{2023ApJ...950L...9S}. The diagnostic explosion energy $E_\mathrm{diag}$,  the PNS baryonic mass $M_\mathrm{PNS}$, and the mass accretion rate $\dot M$ are evaluated when the bounce shock reaches a radius of 2000\,km at the post-bounce time $t_{2000}$. The mass accretion rate is evaluated at a radius of 500\,km. The post-bounce time at which the shock reaches 400\,km, denoted as $t_{400}$, is a proxy for a time of the shock revival.}
  \label{table}
\end{table*}

\subsection{Setup}

To investigate the dynamics of the collapsing stellar core, we perform axisymmetric neutrino-radiation hydrodynamic simulations using the \texttt{3DnSNe} code \citep{2016MNRAS.461L.112T}. This code incorporates the isotropic diffusion source approximation to treat three-flavor neutrino transport \citep{2009ApJ...698.1174L,2014ApJ...786...83T,2018ApJ...853..170K}. For the nuclear matter properties, the LS220 equation of state \citep{1991NuPhA.535..331L} is adopted. We solve the $\alpha$-chain reaction network with 13 nuclides from $^4$He to $^{56}$Ni to estimate the nuclear heating rate \citep{2014ApJ...782...91N}. The simulated region is a sphere of a radius of 5000\,km and the simulations are stopped when the bounce shock reaches the boundary. The spatial resolution is $n_r\times n_\theta=512\times128$, where $n_r$ and $n_\theta$ are the radial and azimuthal resolutions, respectively. The initial condition for our simulations is the 15\,selected progenitor models from \citet{2021A&A...645A...5S,2023ApJ...950L...9S}. The models developed in this study are summarized in Table \ref{table}.

\subsection{Dynamics}
\label{sec_Dynamics}
The  collapse of the iron core continues until the central density reaches the nuclear saturation density. The core then bounces and a shock wave is formed, which is stalled at a radius of $\sim150$\,km in the first $\sim0.1$\,s. If neutrinos from the neutrinosphere at $\sim10$\,km sufficiently heat the matter behind the stalled shock, the shock wave can be revived. The star successfully explodes if the stellar mantle is gravitationally unbound.

Figure \ref{rsh} shows the radius of the bounce shock as a function of the post-bounce time $t_\mathrm{pb}$. One can see that the bounce shock is stalled in the first $\sim0.15$\,s after the core bounce, but after that, all of the models except for the $65M_\odot$ single star model show the shock revival regardless of their mass. Since the $65M_\odot$ model is qualitatively different from the other models, we describe this model separately in Appendix \ref{65M}. Our models with 13--$40M_\odot$ are different from the previous simulations in \citetalias{2021ApJ...916L...5V}, in which some models with similar masses did not show the shock revival. Although differences in spatial resolutions, the numerical schemes for the neutrino transport, and the treatment of microphysics may account for the discrepancies between the simulation codes, the origin has not been clearly identified \citep{2018MNRAS.481.4786J,2019MNRAS.490.4622N,2025ARNPS..75..425J}. 

   \begin{figure}
        \centering
        \includegraphics[width=\hsize]{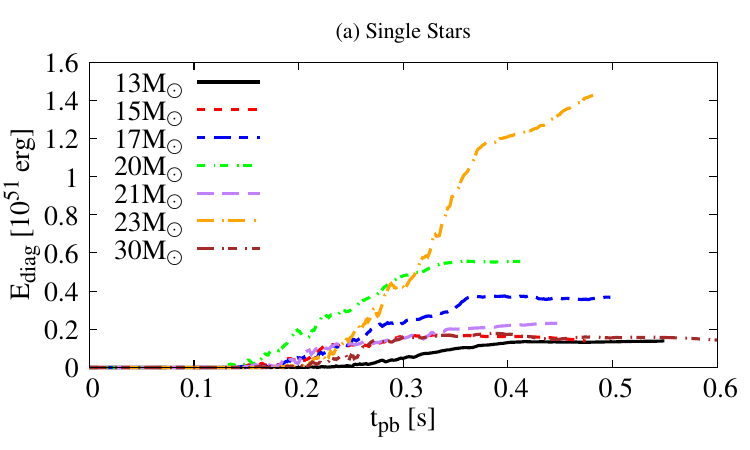}
        \includegraphics[width=\hsize]{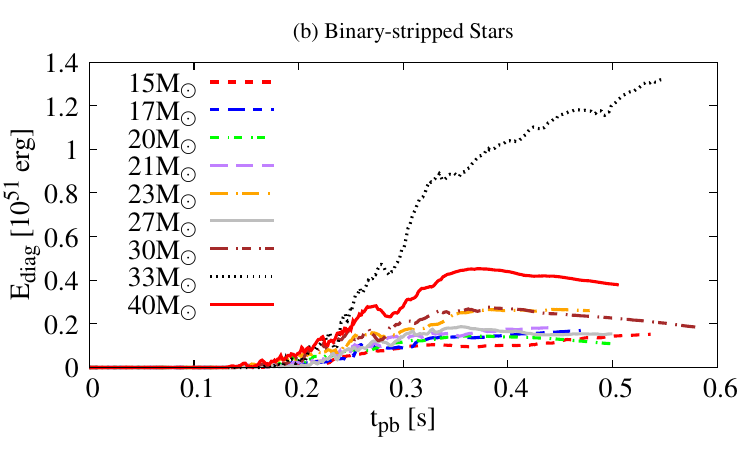}
        \caption{The diagnostic explosion energy $E_\mathrm{diag}$ as a function of the post-bounce time $t_\mathrm{pb}$ for (a) single and (b) binary-stripped stars.}
        \label{Ediag}%
    \end{figure}

    \begin{figure}
        \centering
        \includegraphics[width=\hsize]{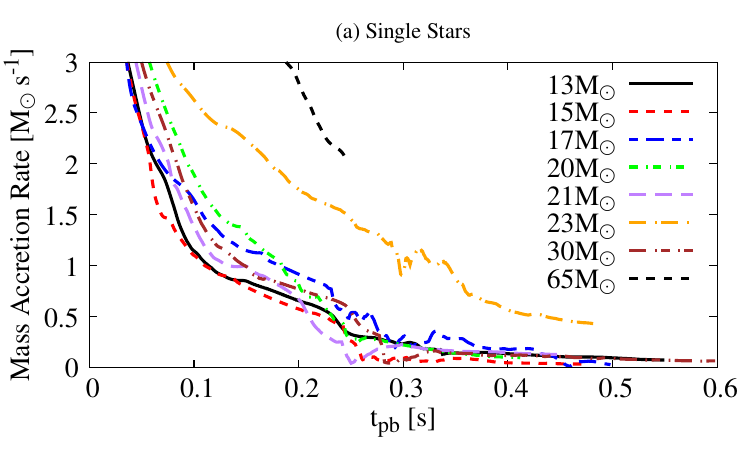}
        \includegraphics[width=\hsize]{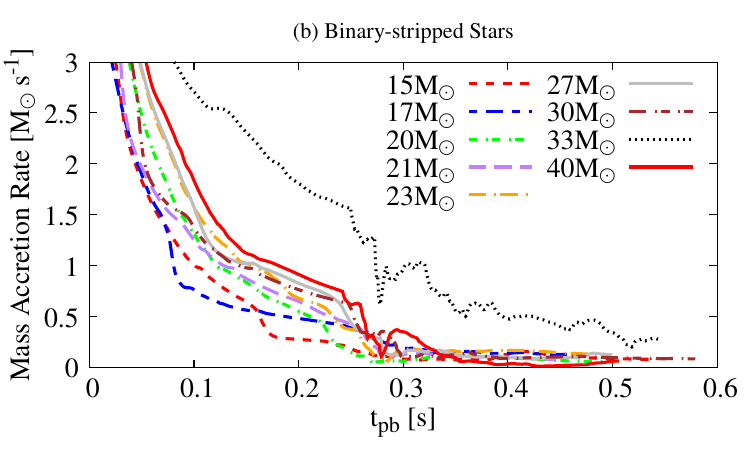}
        \caption{The mass accretion rate $\dot M$ measured at a radius of 500\,km as a function of the post-bounce time $t_\mathrm{pb}$ for (a) single and (b) binary-stripped stars.}
        \label{Macc}%
    \end{figure}

Figure \ref{Ediag} shows the diagnostic explosion energy
\begin{equation}
    E_\mathrm{diag}=\int_D dV\left(\frac{1}{2}\rho v^2+e-\rho\Phi\right),
\end{equation}
where $\rho$ is the density, $v$ is the velocity, $e$ is the internal energy, $\Phi$ is the gravitational potential, and $D$ is the region  where the integrand is positive and the radial velocity is positive. The definition of the diagnostic explosion energy shows minor variations among different groups. For example, we do not take into account the recombination effect of nucleons in the nuclear statistical equilibrium, which can enhance $E_\mathrm{diag}$ \citep{2016ApJ...818..123B,2020ApJ...902..150H}. We note, however, that we consider the heating effect of nuclear burning by solving the $\alpha$-network when the temperature is lower than $5\times10^9$\,K \citep{2014ApJ...782...91N}.

Figure \ref{Ediag} shows that the explosion energy starts increasing when the bounce shock is revived. One can see that the values of $E_\mathrm{diag}$ at the end of the simulations are $\sim(0.1$--$0.6)\times10^{51}$\,erg in almost all models. On the other hand, two models with the single progenitor of $M_\mathrm{ini}=23M_\odot$  and the binary-stripped progenitor of $M_\mathrm{ini}=33M_\odot$ show exceptionally high values of $E_\mathrm{diag}>1\times10^{51}$\,erg.

The time evolution of the shock radius and the explosion energy reflects the structure of the progenitor. In particular, the two models which show energetic explosions with $E_\mathrm{diag}>1\times10^{51}$\,erg are the stars with the high compactness parameters, as shown in Fig.~\ref{xi}. Fig.~\ref{Macc} shows the mass accretion rates $\dot M$ measured at a radius of 500\,km. One can find that the two models with high $E_\mathrm{diag}$ show higher $\dot M$ than the other models do. In fact, $\dot M$ for these models exceeds $1M_\odot$\,s$^{-1}$ when the bounce shock reaches a radius of 400\,km, while the one for the other models is below $1M_\odot$\,s$^{-1}$ at the same time. This high mass accretion rate induces high neutrino heating rates and hence the high explosion energies \citep[e.g.][]{2020MNRAS.491.2715B,2021Natur.589...29B,2025MNRAS.536..280N}. 

The mass accretion after the shock revival is one of the characteristic features of multidimensional supernova models and is qualitatively different from spherically symmetric models. This behavior arises because the explosion geometry is intrinsically aspherical; more specifically, accretion and outflow coexist in the post-shock region \citep[e.g.][]{2023ApJ...954..114W}. We note, however, that the explosion geometry in the simulations is strongly influenced by axisymmetry, since the sloshing mode of the standing accretion shock instability is artificially enhanced in two-dimensional simulations. As a result, the accretion and ejecta morphologies differ from those in fully three-dimensional simulations \citep{2008ApJ...678.1207I,2012ApJ...759....5B,2013ApJ...770...66H}.

\begin{figure}
        \centering
        \includegraphics[width=\hsize]{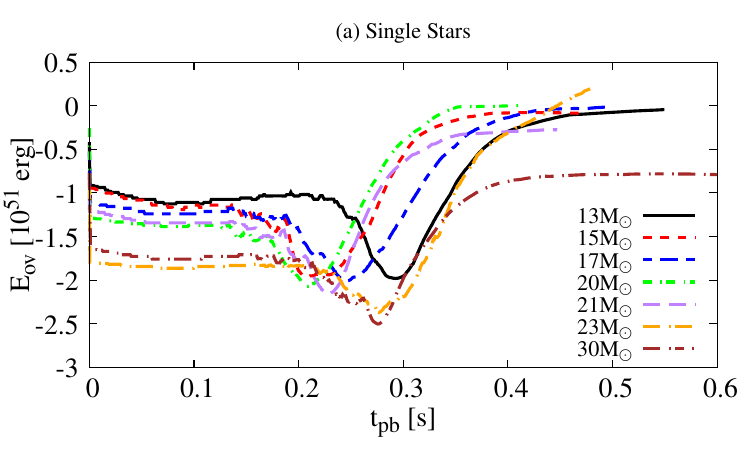}
        \includegraphics[width=\hsize]{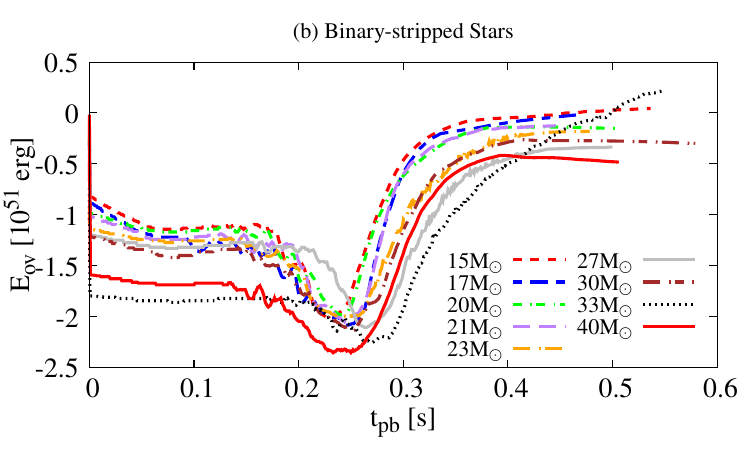}
        \caption{The explosion energy $E_\mathrm{ov}$ that considers the binding energy of the overburden as a function of the post-bounce time $t_\mathrm{pb}$ for (a) single and (b) binary-stripped stars.}
        \label{Etot}%
    \end{figure}

Light-curve modeling of an observed supernova sample indicates that Type Ib supernovae show explosion energies of $\sim(0.5$--$2.3)\times10^{51}$\,erg \citep{2018A&A...609A.136T}. On the other hand, late-time spectroscopy of another sample leads to explosion energies of $\sim(0.51$--$0.75)\times10^{51}$\,erg and suggests that they seldom exceed $1\times10^{51}$\,erg \citep{2025ApJ...994...49F}. Although the dispersion differs across the literature,  the diagnostic explosion energy in our models roughly reproduces the explosion energy of observed supernova events. We have to note, however, that $E_\mathrm{diag}$ cannot be directly compared with the observations  because it does not take into account the overburden of the stellar mantle between the bounce shock and the stellar surface \citep{2016ApJ...818..123B}. Fig.~\ref{Etot} shows the total explosion energy $E_\mathrm{ov}$ that considers the overburden effect as a function of time. Here we define $E_\mathrm{ov}$ as $E_\mathrm{diag}+E_\mathrm{bind}$, where $E_\mathrm{bind}<0$ is the binding energy of the mantle between the shock and the surface. The binding energy is defined as
\begin{eqnarray}
E_\mathrm{bind}=\int_{M_r(r_\mathrm{sh})}^{M_r(r_\mathrm{surf})}\left(e-\frac{GM_r}{r}\right)dM_r,
\end{eqnarray}
where $M_r(r)$ is the mass coordinate that corresponds to a radius $r$, $r_\mathrm{sh}$ is the shock radius, and $r_\mathrm{surf}$ is the stellar radius. We estimate $E_\mathrm{bind}$ using the original progenitor models to consider the binding energy outside of the simulated region of $r<5000$\,km.

       \begin{figure}
        \centering
        \includegraphics[width=\hsize]{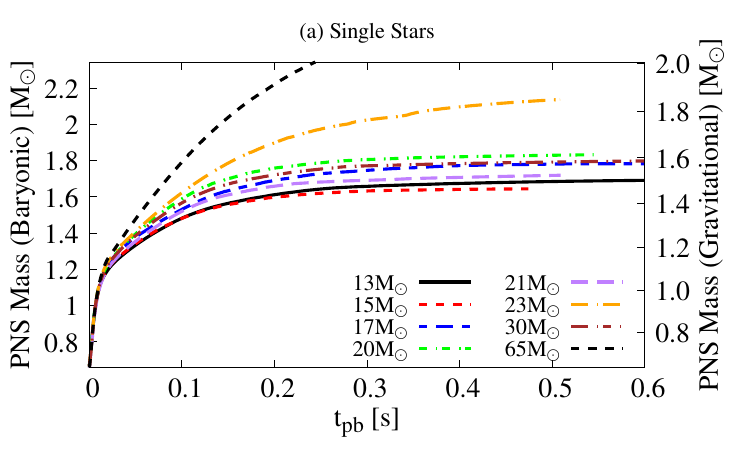}
        \includegraphics[width=\hsize]{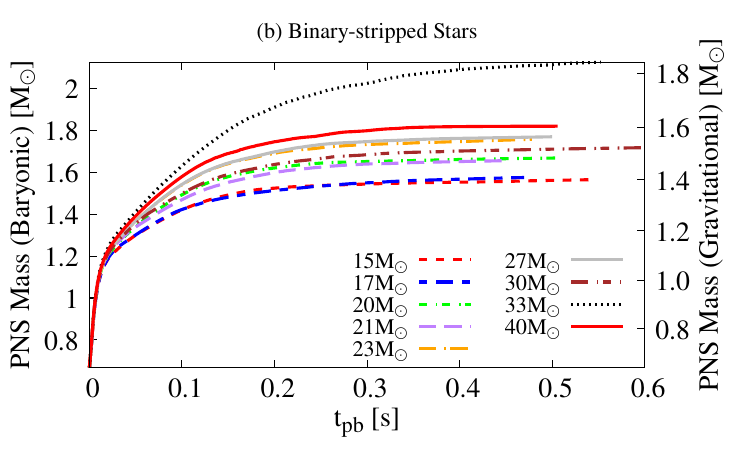}
        \caption{The PNS mass as a function of the post-bounce time $t_\mathrm{pb}$ for (a) single and (b) binary-stripped stars. The PNS is defined as the region where the density is higher than $10^{11}$\,g cm$^{-3}$.}
        \label{PNS}%
    \end{figure}

From the definition of $E_\mathrm{bind}$, it follows that $E_\mathrm{ov}$ should coincide with the diagnostic explosion energy when the shock reaches the stellar surface. In fact, when the shock radius exceeds $\sim10^5$\,km, the contribution of $E_\mathrm{bind}$ becomes negligible. However, Fig.~\ref{Etot} shows that $E_\mathrm{ov}$ stays negative until the end of the simulations in almost all of our models. Note that O burning outside of the simulated region, which is not considered when we estimate $E_\mathrm{ov}$, plays an important role in making the energy positive \citep{2009ApJ...694..664M,2013ApJ...771...27Y}.
In addition, recent three-dimensional long-term simulations report that the diagnostic energy can continue to increase beyond the first second after the core bounce because of neutrino heating powered by accretion on the protoneutron star (PNS) \citep{2021ApJ...915...28B,2024ApJ...964L..16B}. These indicate that long-term simulations beyond a few seconds are indispensable to accurately predict observed values of the explosion energy.

Figure \ref{PNS} shows the time evolution of the PNS baryonic mass $M_\mathrm{PNS}$. Here we define the PNS as the region where the density is higher than $10^{11}$\,g cm$^{-3}$. The PNS mass increases as time passes because of the mass accretion.  In all of our models except for the $65M_\odot$ single star, $M_\mathrm{PNS}$ is lower than the maximum mass of NSs at the end of the simulations. We note, however, that the PNS mass could continue to increase at later times through long-term fallback accretion in some cases \citep{2021MNRAS.506.1462N,2022ApJ...926....9J}. For example, \citet{2021MNRAS.506.1462N} reported that the PNS mass increased by $\sim0.1M_\odot$ after $t_\mathrm{pb}=1$\,s for a wide range of progenitor models, based on their two-dimensional long-term simulations.

The late-time accretion has been reported in some previous simulations for BH-forming supernovae \citep{2018MNRAS.477L..80K,2021ApJ...914..140P,2021MNRAS.503.2108P,2022MNRAS.512.4503R,2025MNRAS.538..572S,2025ApJ...987..164B}. For example, \cite{2026arXiv260501405E} performed long-term two-dimensional simulations for BH-forming supernova explosions. In their simulations, stars with $\xi_{2.5}\gtrsim0.40$ formed a BH at $t_\mathrm{pb}=0.7$--4.4\,s. Their result suggests that long-term simulations beyond $t_\mathrm{pb}=1$\,s are needed to discriminate between an NS and a BH as a final product of supernova explosions if the compactness parameter of the progenitor is relatively high. On the other hand, as shown in Table \ref{table}, most of our models show the mass accretion rate as low as $\dot{M}\lesssim0.18M_\odot$\,s$^{-1}$ at $t_\mathrm{pb}=t_{2000}$ and the PNS mass is lower than $2M_\odot$ at the end of the simulations. This suggests that these PNSs are not likely to implode as a BH. However, the models with the single progenitor of $M_\mathrm{ini}=23M_\odot$  and the binary-stripped progenitor of $M_\mathrm{ini}=33M_\odot$, which have high compactness parameters of $\xi_{2.5}\sim0.6$, show $\dot M=0.55$ and $0.50M_\odot$\,s$^{-1}$, respectively, at $t_\mathrm{pb}=t_{2000}$. Since these models show high mass accretion rates, the PNS mass continues to increase at the end of simulations, as shown in Fig.~\ref{PNS}. These models may form a BH at $t_\mathrm{pb}\gtrsim1$\,s if we perform longer-term simulations, but such simulations are computationally expensive and are left to future studies.

\subsection{Correlations between compactness and observables}


   \begin{figure}
        \centering
        \includegraphics[width=\hsize]{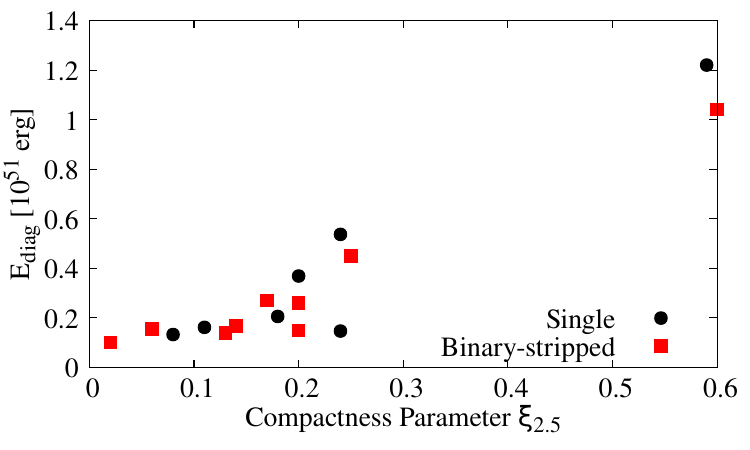}
        \includegraphics[width=\hsize]{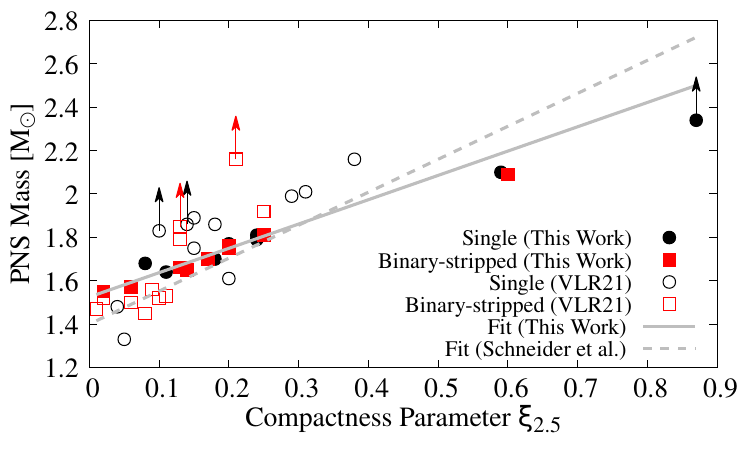}
        \caption{The correlations between the compactness parameter and (top) the diagnostic energy and (bottom) the PNS mass. In the bottom panel, results of the simulations in \citetalias{2021ApJ...916L...5V} are also shown. The arrows indicate models without the shock revival, which will form a stellar-mass BH. The gray lines indicate the fitting formulae from Eqs.~(\ref{fit1}) and (\ref{fita2}).}
        \label{xi_pns}%
    \end{figure}


Recent two-dimensional \citep[e.g.][]{2015PASJ...67..107N} and three-dimensional simulations \citep[e.g.][]{2024ApJ...964L..16B,2025MNRAS.536..280N} for supernova explosions of single stars have shown that there are correlations between the compactness parameter and the explosion properties. Such correlations are useful to predict outcomes of supernovae without performing computationally expensive simulations \citep[see also][]{2015ApJ...801...90P,2020ApJ...898..139W}. 

Figure \ref{xi_pns} shows how the compactness parameter correlates with the diagnostic explosion energy and the PNS mass, respectively. One can find that $\xi_{2.5}$ correlates positively with both $E_\mathrm{diag}$ and $M_\mathrm{PNS}$ for both single and binary-stripped stars. The correlations  can be interpreted through the dependence of the mass accretion rate on the compactness parameter. Since progenitors with a higher $\xi_{2.5}$ have a higher density core, the mass accretion rate becomes higher. This naturally explains the correlation between $\xi_{2.5}$ and $M_\mathrm{PNS}$. In addition, the higher mass accretion rate results in a higher neutrino luminosity and hence a higher explosion energy. We have to note, however, that $E_\mathrm{diag}$ is not saturated in our simulations. In order to robustly establish the correlation, simulations with a longer term are needed, which is beyond the scope of this study.

Since the mass accretion rate is as low as $\sim0.1M_\odot$\,s$^{-1}$ at $t_\mathrm{pb}\sim0.5$\,s in almost all of our models, the PNS mass is expected to be saturated at the end of the simulations. Hence it is easier to compare the PNS mass with previous results than to compare the explosion energy. Fig.~\ref{xi_pns} compares the PNS mass obtained by our simulations and the results of the two-dimensional simulations in \citetalias{2021ApJ...916L...5V}.
They adopted single and binary progenitor models developed in \citet{2021A&A...656A..58L} and performed neutrino-radiation hydrodynamic simulations with the \texttt{FORNAX} code \citep{2019ApJS..241....7S}. Although their simulations adopt different codes and progenitor models from ours, their models follow a similar correlation between the compactness parameter and the PNS mass. There are four exceptions, however, where the stalled shock is not revived. In these models, a BH as heavy as the star itself will be formed after the core-collapse event. Still, if we focus on the models with successful explosions, the positive correlation is robust against the details in the simulations. In addition, as discussed in Appendix \ref{appen1}, the semi-analytic models in \citet{2021A&A...645A...5S} also show the similar correlation between $M_\mathrm{PNS}$ and $\xi_{2.5}$. At $\xi_{2.5}\lesssim0.3$, the simulations result in larger PNS masses than the semi-analytic models do.

 As shown in Fig.~\ref{xi_pns}, the $\xi_{2.5}$--$M_\mathrm{PNS}$ relation in our models is highly linear and is described by a fitting formula
\begin{eqnarray}
    \frac{M_\mathrm{PNS}}{M_\odot}\approx1.12\xi_{2.5}+1.53 \label{fit1}
\end{eqnarray}
for $\xi_{2.5}\lesssim0.4$, which can be applied to both single and Case B stars. We do not take into account the models with high compactness parameters of $\xi_{2.5}\approx0.6$ to derive this formula because the PNS mass is still gradually increasing at the end of the simulations. We find that the slope for our fitting formula (\ref{fit1}) is shallower than expected from the models in \citetalias{2021ApJ...916L...5V}. The reason for the difference is unclear. One possible explanation is that the models developed with the \texttt{3DnSNe} code tend to achieve shock revival more easily than the \texttt{FORNAX} models \citep{2024ApJ...964L..16B,2025MNRAS.536..280N}. As a result, the resulting PNS masses in our models are generally smaller and are likely less sensitive to the progenitor compactness.

     \begin{figure}
        \centering
        \includegraphics[width=\hsize]{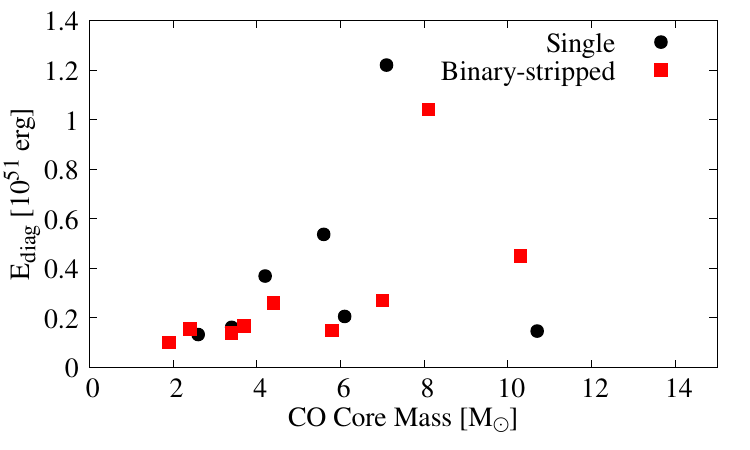}
        \includegraphics[width=\hsize]{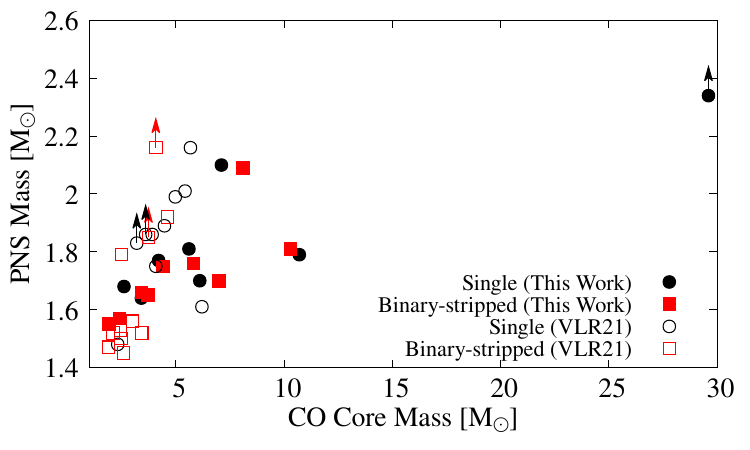}

        \caption{The diagnostic explosion energy and the PNS mass as a function of the CO core mass.  Results of the simulations in \citetalias{2021ApJ...916L...5V} are also shown. The arrows indicate models without the shock revival.  }
        \label{PNS_CO}%
    \end{figure}

Figure \ref{PNS_CO} shows the diagnostic explosion energy and the PNS mass as a function of the CO core mass. We can see that $E_\mathrm{diag}$ and $M_\mathrm{PNS}$ are positively correlated with $M_\mathrm{CO}$.   The scatters of $E_\mathrm{diag}$ and $M_\mathrm{PNS}$ are relatively large, compared with the result in Fig.~\ref{xi_pns}.  This suggests that $\xi_{2.5}$, which parametrizes the core structure at the pre-supernova phase, is a better indicator for $E_\mathrm{diag}$ and $M_\mathrm{PNS}$ than $M_\mathrm{CO}$. The difference between the single and Case B stars could be attributed to the carbon mass fraction $X_\mathrm{C}$ after helium burning. Recent stellar models suggest that the stellar evolution after helium burning can be described as a function of two variables, $M_\mathrm{CO}$ and $X_\mathrm{C}$ \cite[e.g.][]{2020MNRAS.499.2803P,2020ApJ...890...43C}. The Case B stripping significantly enhances $X_\mathrm{C}$ \citep{2021A&A...645A...5S}, and as a result, it changes the pre-supernova core structure even if the CO core mass is the same. Although we may be able to develop fitting formulae for $E_\mathrm{diag}$ and $M_\mathrm{PNS}$ as a function of $M_\mathrm{CO}$ and $X_\mathrm{C}$ that can applicable to both single and binary-stripped stars, such formulae will become highly nonlinear \citep{2020MNRAS.499.2803P}.

   \begin{figure}
        \centering
        \includegraphics[width=\hsize]{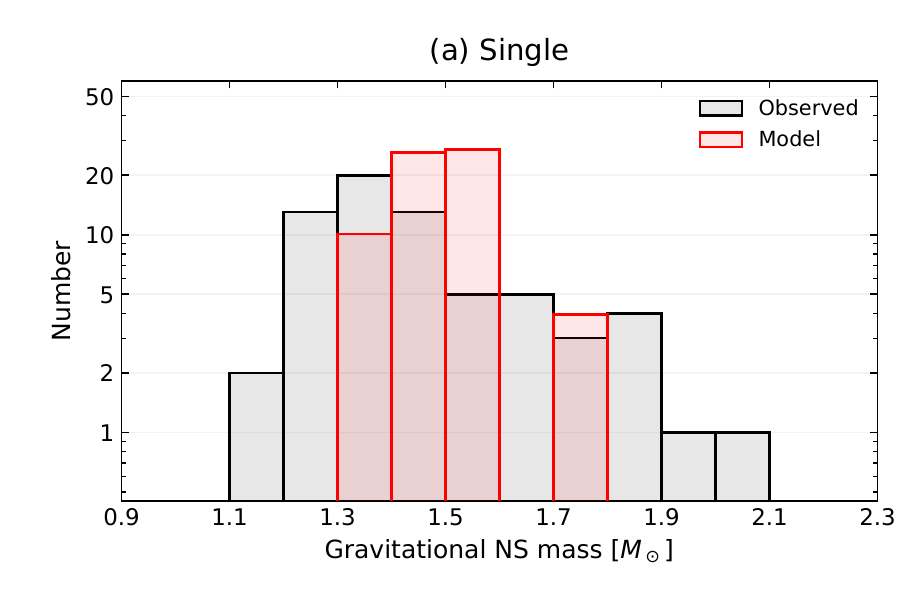}
        \includegraphics[width=\hsize]{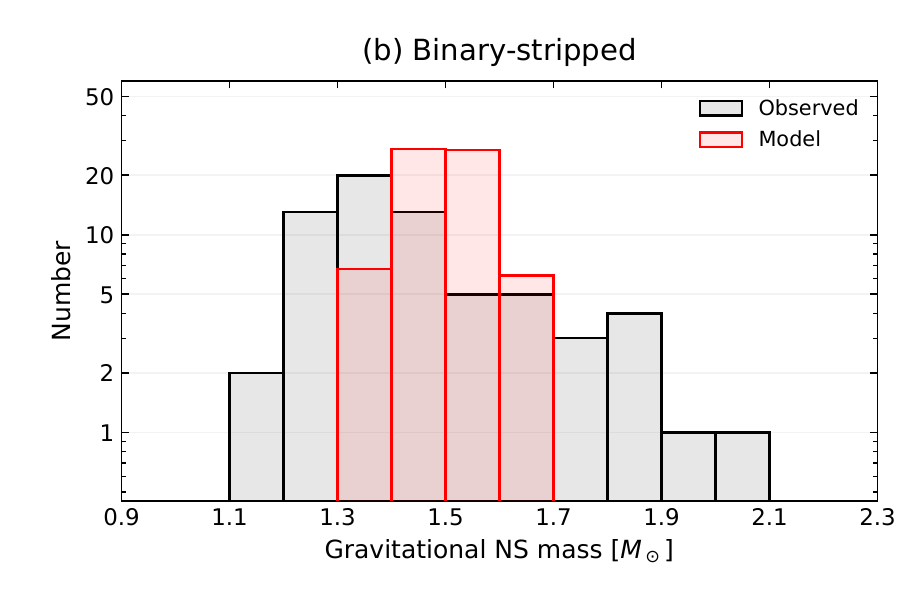}
        \caption{The histogram for the NS mass distribution. The observed NSs \citep{2016ARA&A..54..401O} are shown in black and the theoretical prediction is shown in red. The model prediction is determined by the fitting formula in Eq.~(\ref{fit1}) and the Salpeter initial mass function.}
        \label{NS_obs}%
    \end{figure}

Eq.~(\ref{fit1}) is useful to predict the mass function of NSs. Fig.~\ref{NS_obs} is a histogram for the NS gravitational mass  from our models and observed samples in \citet{2016ARA&A..54..401O}. Since the number of the models is limited, we do not directly use the PNS masses obtained in our simulations. Instead, we use the fitting formula, Eq.~(\ref{fit1}), to estimate the NS mass of the progenitors in \citet{2021A&A...645A...5S,2023ApJ...950L...9S}. We exclude the BH-forming models based on the semi-analytic  prescription \citep{2016MNRAS.460..742M}.  We then assume the Salpeter initial mass function \citep{1955ApJ...121..161S} to predict the NS mass distribution. The model prediction is normalized so that the predicted number of NSs matches the number of NSs in the sample reported by \citet{2016ARA&A..54..401O}. 

The figure shows that our theoretical prediction quantitatively reproduces NSs of mass 1.3--$1.8M_\odot$. The figure also shows, however, that NSs lighter than $\sim1.3M_\odot$ and heavier than $\sim1.8M_\odot$ do not appear in the theoretical estimate. The origins of these NSs are not clear. The low-mass NSs could originate from low-mass progenitors, as pointed out in \citet{2018MNRAS.481.3305S,2025PhRvL.134g1403M}. In such low-mass stars, $R(M)$ that appears in the definition of $\xi_{2.5}$ (see Eq.~(\ref{xi_2.5})) can be located outside of the iron core and hence Eq.~(\ref{fit1}) is not applicable. We may use another parameter such as the free-fall timescale \citep{2023ApJ...945...19T} to develop a formula applicable to a wider mass range. The high-mass NSs may be produced by explosions of a star with a high compactness parameter. In fact, if we extrapolate Eq.~(\ref{fit1}) to $\xi_{2.5}=0.6$, we can obtain an NS with the gravitational mass $\sim1.9M_\odot$. However, such high-mass NSs do not appear in the figure because the stars with $\xi_{2.5}\sim0.6$ form a BH if we adopt the semi-analytic prescription. This result, however, is highly uncertain and should be verified by long-term neutrino-radiation hydrodynamic simulations, which are beyond the scope of this work. In addition, in order to reproduce the mass of  PSR J0740+6620, $(2.08\pm0.07)M_\odot$ \citep{2021ApJ...915L..12F}, $\xi_{2.5}\sim0.81$ is required. This value is higher than the compactness peak. This may suggest that the PNS mass continues to grow at $t_\mathrm{pb}>0.5$\,s for the stars at the compactness peak and Eq.~(\ref{fit1}) should be modified.

      \begin{figure}
        \centering
        \includegraphics[width=\hsize]{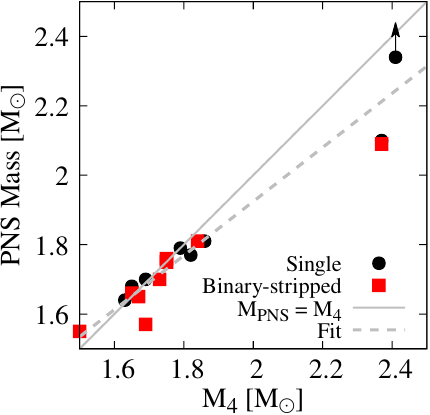}

        \caption{The correlation between $M_4$ and the PNS mass $M_\mathrm{PNS}$. The arrow indicates a model without the shock revival. The gray lines indicate a relation $M_4=M_\mathrm{PNS}$ and the fitting formula from Eq.~(\ref{fit_M4}).}
        \label{M4}%
    \end{figure}

In addition to the compactness parameter, there is another quantity, $M_4$, which can predict the PNS mass from the progenitor structure. It is defined as $M_4=M(s=4)/M_\odot$, where $M(s=4)$ is the mass coordinate at which the entropy per nucleon is equal to four. Physically, $M_4$ corresponds to the position of the  base of the oxygen shell. The accretion of the oxygen shell on the PNS leads to a drop in the mass accretion rate and hence the shock revival \cite[e.g.][]{2016ApJ...818..124E,Boccioli2023}. Based on this physical picture, one can expect a correlation between $M_4$ and $M_\mathrm{PNS}$. In fact, \citet{2021A&A...645A...5S} confirmed this correlation using their progenitor models and the semi-analytic approach for explosion \citep{2016MNRAS.460..742M}.   

Fig.~\ref{M4} shows $M_4$ and $M_\mathrm{PNS}$ for our models. One can find a positive correlation between the two quantities for both single and binary-stripped stars. Except for the two models with the highest $M_4$, $M_4$ and $M_\mathrm{PNS}$ coincide with each other within $10\%$. A similar correlation between the PNS mass and the Si/O interface mass coordinate has been found in previous simulations in \citet{2024ApJ...964L..16B}.  The two outliers correspond to the single star with the initial mass of $23M_\odot$ and the binary-stripped star of $33M_\odot$, which have relatively high compactness of $\xi_{2.5}\sim0.6$. In these models, the high compactness parameters lead to high mass accretion rates, which result in high neutrino luminosities. Because of the strong neutrino heating, the bounce shock is revived before the accretion of the oxygen shell and then the PNS mass becomes smaller than $M_4$. Also, the PNS mass in these models may continue to increase at a later time, as discussed in Section \ref{sec_Dynamics}.

Based on the data in Fig.~\ref{M4}, we can develop a fitting formula 
\begin{eqnarray}
            \frac{M_\mathrm{PNS}}{M_\odot}\approx0.78 \frac{M_4}{M_\odot}+0.37. \label{fit_M4}
\end{eqnarray}
Here we ignored the stars at the compactness peak. In addition to the $\xi_{2.5}$--$M_\mathrm{PNS}$ relation, this correlation is also useful to predict the remnant mass from the progenitor structure. In order to discuss how well $\xi_{2.5}$ and $M_4$ describe the PNS mass, we calculate the  standard deviation
\begin{eqnarray}
    \sigma=\sqrt{\frac{1}{n}\sum_i{(M_{\mathrm{model},\,i}-M_{\mathrm{fit},\,i})^2}},
\end{eqnarray}
for Eqs.~(\ref{fit1}) and (\ref{fit_M4}), where $n=14$ is the number of the models used in the fitting and $M_{\mathrm{model},\,i}$ and $M_{\mathrm{fit},\,i}$ are the PNS masses obtained from the models and the fitting formulae, respectively. We obtain $\sigma=0.024M_\odot$ for Eq.~(\ref{fit1}) and $\sigma=0.035M_\odot$ for Eq.~(\ref{fit_M4}), which indicate that $\xi_{2.5}$ is a better indicator of $M_\mathrm{PNS}$ at least for our models.

\subsection{Neutrinos}
   \begin{figure*}
        \centering
        \includegraphics[width=0.8\hsize]{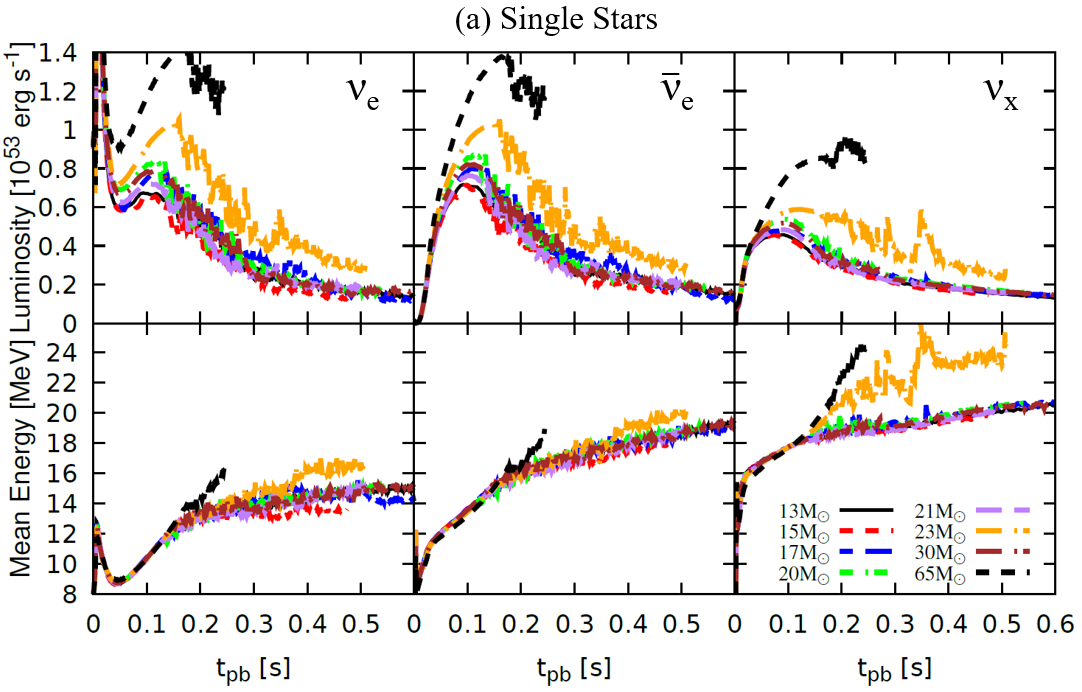}
        \includegraphics[width=0.8\hsize]{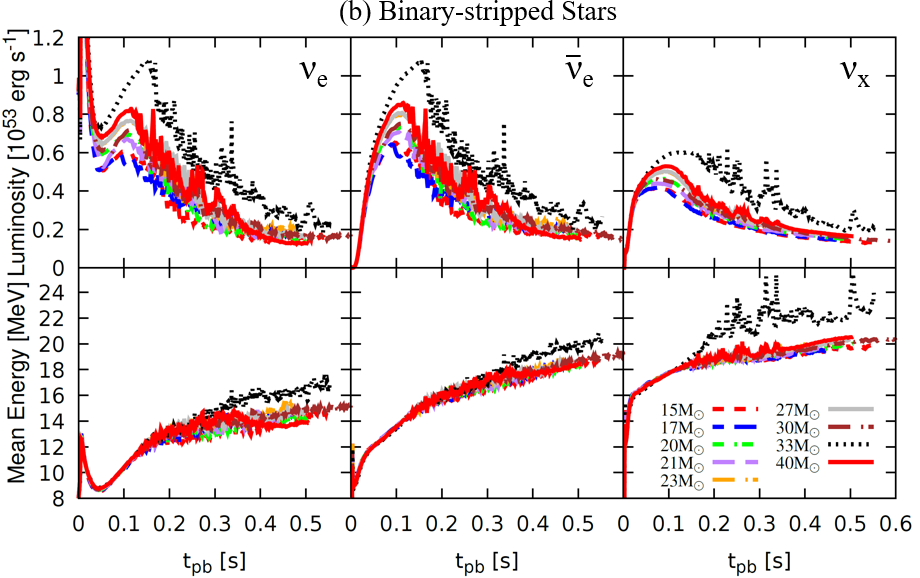}
        \caption{The neutrino luminosity and mean energy for (a) single and (b) binary-stripped stars.}
        \label{Lnu}%
    \end{figure*}
   \begin{figure}
        \centering
            \includegraphics[width=\hsize]{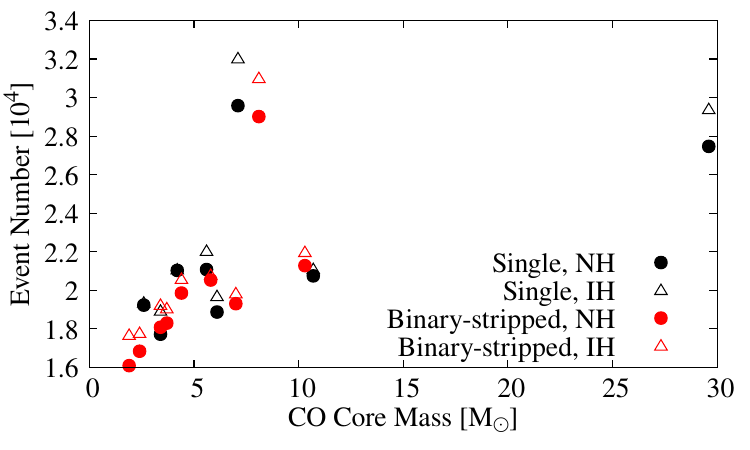}
        \includegraphics[width=\hsize]{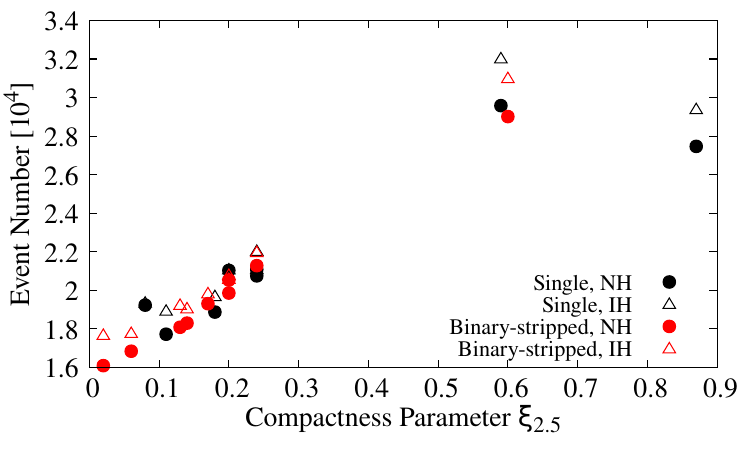}
        \caption{The expected neutrino event number integrated until $t_\mathrm{pb}=0.4$\,s from a supernova event at 10\,kpc away observed by Hyper-Kamiokande. The horizontal axis indicates the initial mass in the top panel and the compactness parameter $\xi_{2.5}$ in the bottom panel. NH (IH) stands for the normal (inverted) mass hierarchy for neutrinos.}
        \label{HK}%
    \end{figure}

Figure \ref{Lnu} shows the luminosity and the mean energy for $\nu_e$, $\bar{\nu}_e$, and $\nu_x$\footnote{The time series data for the neutrino luminosity and mean energy are available in \url{https://doi.org/10.5281/zenodo.20427462}.}. In all of the models, the neutrino emission follows a similar time evolution. Just after the core bounce, the neutronization burst appears in the $\nu_e$ luminosity. The $\bar{\nu}_e$ and $\nu_x$ luminosities gradually increase until $t_\mathrm{bp}\sim0.1$\,s and reach a peak. The mean energy of each flavor of neutrinos follows the hierarchy of $\langle\epsilon_{\nu_e}\rangle<\langle\epsilon_{\bar{\nu}_e}\rangle<\langle\epsilon_{\nu_x}\rangle$, which is often observed in supernova models. The hierarchy arises because the neutrinosphere for $\nu_x$ forms deepest, whereas the one for $\nu_e$ forms shallowest.

From Fig.~\ref{Lnu}, one can see that the single $23M_\odot$ model and the Case B $33M_\odot$ model show significantly higher neutrino luminosity and the mean energy than the other models do. These stars are located at the compactness peak shown in Fig.~\ref{xi} and thus the mass accretion rate for the models is higher than the ones for the other models. The high neutrino luminosity and mean energy are attributed to the high mass accretion rate because the neutrino emission at this stage is powered by the mass accretion on the PNS.

In Fig.~\ref{HK}, we estimate the event number of neutrinos from a nearby supernova event  observed by Hyper-Kamiokande \citep{2018arXiv180504163H}. Here, we assume that the supernova appears at 10\,kpc away from the Solar System and integrate the neutrino signal until $t_\mathrm{pb}=0.4$\,s. The event rate is estimated as
\begin{eqnarray}
     \frac{dN_\nu}{dt}=N_\mathrm{tar}\int_{E_\mathrm{th}}^\infty F(E)\sigma(E) dE,
\end{eqnarray}
where $E$ is the neutrino energy, $F(E)$ is the neutrino flux that arrives on Earth, $N_\mathrm{tar}$ is the number of the target protons, and $E_\mathrm{th}=8.3\,$MeV is the threshold energy \citep{2017ApJ...848...48K}. The inverse-$\beta$ decay cross sections $\sigma(E)$ are given as \citep{2002RvMP...74..297B}
\begin{eqnarray}
     \sigma(E)=9.52\times10^{-44}\,\mathrm{cm^2}\,\left(\frac{E_{e^+}p_{e^+}}{1\,\mathrm{MeV}^2}\right)^2,
\end{eqnarray}
where $E_{e^+}$ and $p_{e^+}$ are the energy and momentum of positrons, respectively. Considering the Mikheyev--Smirnov--Wolfenstein (MSW) effect in the stellar envelope, the electron antineutrino flux is estimated as
$F_{\bar{\nu}_e}=pF^0_{\bar{\nu}_e}+(1-p)F^0_{\bar{\nu}_X}$,
where $F^0_{\bar{\nu}_e}$ and $F^0_{\bar{\nu}_X}$ are the fluxes estimated without considering the MSW effect. The coefficient $p$ is given by $p=\cos^2\theta_{12}\cos^2\theta_{13}\approx0.678$ for the normal mass hierarchy and $p=\sin^2\theta_{13}\approx0.022$ for the inverted hierarchy \citep{2024PhRvD.110c0001N}.

Figure \ref{HK} shows an obvious  correlation between the neutrino event number and the compactness parameter, whereas the correlation between the neutrino signal and the initial stellar mass is less clear. This correlation with the compactness parameter originates from the correlation between the compactness and the mass accretion rate \citep{2022MNRAS.512.2806N,2023MNRAS.526.5900V}. Since the neutrino emission is powered by the mass accretion, both the luminosity $L$ and the mean energy $\epsilon$ depend on $\dot M$ and hence CO mass and compactness \citep{2018MNRAS.475.1363H}. The neutrino event number is dependent on both $L$ and $\epsilon$. In fact, $dN_\nu/dt$ is roughly proportional to $L\epsilon^2$. In this case, the progenitor dependence of $L$ is the dominant factor to explain the result in Fig.~\ref{HK}. The correlation  can be used to infer the structure of the progenitor \citep{2017JPhG...44k4001H} regardless of details in the binary interaction during the stellar evolution.


\section{Conclusions}
\label{sec:conclusions}
In this study, we performed two-dimensional supernova simulations for single and Case B binary-stripped progenitors.
We have shown that binary stripping changes the mapping among initial stellar mass, CO core mass,  and pre-supernova core structure. \citet{2021ApJ...916L...5V} demonstrated that this structural difference can alter the relative explodability of single and binary-stripped stars with the same initial mass. Here, we address the complementary question of whether binary stripping also changes the relation between progenitor structure and the properties of models undergoing successful shock revival. We find that, once characterized by the compactness parameter, single and Case B binary-stripped progenitors follow shared trends in diagnostic explosion energy, PNS mass, and neutrino signal.

Based on our models, we 
derived correlations between $\xi_{2.5}$ and $E_\mathrm{diag}$, $M_\mathrm{PNS}$, and $N_\nu$. Since the PNS mass is almost converged by the end of our simulations, the $\xi_{2.5}$--$M_\mathrm{PNS}$ relation is quantitatively established at least for stars with a low compactness parameter. We developed fitting formula (\ref{fit1})  for the $\xi_{2.5}$--$M_\mathrm{PNS}$ relation. On the other hand, $E_\mathrm{diag}$ can continue to increase beyond $1$\,s after the core bounce \citep{2021ApJ...915...28B,2024ApJ...964L..16B} and $M_\mathrm{PNS}$ can also continue to grow if $\xi_{2.5}$ is higher than $\sim0.4$ \citep{2026arXiv260501405E}. In addition, the overburden outside the shock wave can significantly lower the explosion energy \citep{2016ApJ...818..123B}. In order to predict the asymptotic outcome of explosions, it is desirable to perform long-term simulations with the multi-dimensional geometry.

\cite{2023ApJ...950L...9S} suggested that BH formation of binary-stripped stars can explain the mass gap in the BHMF on the basis of the semi-analytic prescription for stellar core-collapse \citep{2016MNRAS.460..742M}. In all of our models except for the $65M_\odot$ single star, however, the central object stayed a NS until the end of the simulations. Nonetheless, as discussed in Section \ref{sec_Dynamics}, the PNS mass for the stars at the compactness peak can continue to increase at $t\gtrsim0.5$\,s. If this is the case, these stars may result in a BH-forming supernovae \citep{2025ApJ...987..164B,2026arXiv260501405E}. In order to unveil their fates, it is necessary to perform multidimensional long-term simulations, which are beyond the scope of this work.  

We note that predictions for supernova explodability from different neutrino-radiation hydrodynamic simulation codes do not agree with each other. For example, in contrast to our models, \citet{2021ApJ...916L...5V} reported that single stars with the initial masses of $13M_\odot$ and $14M_\odot$ and binary-stripped stars of $17M_\odot$ and $21M_\odot$ did not show shock revival until $t_\mathrm{pb}\sim1\,$s, based on their two-dimensional simulations. In addition, input physics with large uncertainties such as nuclear equations of state can affect the supernova explodability \citep{2013ApJ...764...99S,2013ApJ...765...29C,2018SSRv..214...33B,2020PhRvL.124i2701Y,2020ApJ...902..150H,2026PhRvD.114b3003P,2026ApJ..1003...40R}. In order to unveil the origin of the mass gap in the BHMF with \textit{ab-initio} simulations, longer-term simulations must be performed, the treatment of microphysics must be refined, and agreement between different simulations codes are needed. 

Recent analyses on large samples of stripped-envelope supernovae have found that most of them have $E_\mathrm{exp}$ larger than $0.6\times10^{51}$\,erg and even events with $E_\mathrm{exp}>1\times10^{51}$\,erg are common \citep{2016MNRAS.457..328L,2018A&A...609A.136T}. On the other hand, in the case of Type II supernovae, almost all events have $E_\mathrm{exp} < 1\times10^{51}$\,erg \citep{2025ApJ...994...49F}. Similarly, \citet{2019A&A...628A...7A} pointed out that stripped-envelope supernovae have systematically larger nickel masses, although the result can suffer from observational bias \citep{2021ApJ...922..141O}. Since our simulations are limited to $t_\mathrm{pb}\lesssim0.5$\,s and the explosion energy has not reached to its asymptotic value, unveiling the physical origin of the different distributions is left to future investigation. In addition, Type II supernovae can originate from binary mergers and accretors as well. Investigating explosions of these stars is also important to explain the observations of Type II supernovae.

The binary interaction in close binaries is not limited to the Case B mass transfer. For example, the Case A mass transfer will lead to even lighter CO core mass and more significant differences from the explosion of single stars. Also, apart from binary-stripped stars, accretors and mergers will result in supernova progenitors with different stellar structure. Binary mass transfer can also spin up the accretor and thereby modify both the pre-supernova core structure and the multimessenger signals of the subsequent core collapse \citep{2024ApJ...964...23W}.
In order to understand diversity of supernova explosions, binary population synthesis simulations have been performed \citep[e.g.][]{2020ApJ...898...71B,2021PhRvD.103d3003H,2022ApJS..258...34R,2023ApJS..264...45F,2024MNRAS.532.3926K}. With the help of semi-analytic SN models, it is shown that the evolutionary history of stars matter less for the explosion outcome and that the explosion outcome is more closely related to, e.g., compactness, central entropy etc. This statement is true for single stars of various overshooting parameters \citep{2024A&A...682A.123T}, metallicities, binary-stripped stars, mass accretors and stellar mergers \citep{2023ApJ...954..114W,2024A&A...686A..45S,2025A&A...700A.253S}.  It is still desirable to perform systematic supernova simulations with a wide range of progenitor models to improve the input of binary population synthesis, but performing multi-dimensional simulations for the wide parameter space will require large computational resources. A way to circumvent this difficulty would be the so-called 1D+ simulations,  which take turbulence into account phenomenologically \citep{2019ApJ...887...43M,2019MNRAS.487.5304M,2020ApJ...890..127C,2021ApJ...912...29B,2024MNRAS.528.1158S}.

\begin{acknowledgements}
Numerical computations were carried out on Cray XD2000 at Center for Computational Astrophysics, National Astronomical Observatory of Japan, and FUJITSU Server PRIMERGY CX2550 M7 (Miyabi) at Joint Center for Advanced High Performance Computing (JCAHPC). This work is supported by JSPS KAKENHI Grant Numbers JP23KJ2147, JP23K13107, JP25H02194, JP26K07093. FRNS and EL acknowledge support by the Klaus Tschira Foundation. This work has received funding from the European Research Council (ERC) under the European Union’s Horizon 2020 research and innovation programme (Grant agreement No.\ 945806) and is supported by the Deutsche Forschungsgemeinschaft (DFG, German Research Foundation) under Germany’s Excellence Strategy EXC 2181/1-390900948 (the Heidelberg STRUCTURES Excellence Cluster). KK is supported  by funding from Fukuoka University (Grant No.GR2606). SH is supported by NSF Grant No.~PHY-2209420 and JSPS KAKENHI Grant No. JP23H04899. This work was supported by the NINS-DAAD International Personnel Exchange Program.
\end{acknowledgements}

%
   \bibliographystyle{aa} 
   \bibliography{ref} 

\begin{appendix}
\nolinenumbers
\section{The $65M_\odot$ model: A black-hole forming case}
\label{65M}
In this study, we mainly focused on stars with $M_\mathrm{ini}=13$--$40M_\odot$, which are of interest from the viewpoint of the mass gap in the BHMF. However, the \texttt{3DnSNe} code, which we used to perform the neutrino-radiation hydrodynamic simulations, has not been adopted to develop multidimensional models for failed explosions. In order to investigate such cases with this code, we perform a simulation for the $M_\mathrm{ini}=65M_\odot$ single progenitor model developed in \citet{2021A&A...645A...5S}. This star has a very high compactness parameter of $\xi_{2.5}=0.87$ and is likely to result in a failed explosion and BH formation. Since the model is qualitatively different from the others, we describe it separately in this Appendix.

Figure \ref{rho} shows the density profile for this progenitor model. The density declines more slowly in radius than in the less massive models and hence the compactness parameter for this model is as high as $\xi_{2.5}=0.87$. This value is the highest in the models developed in \citet{2021A&A...645A...5S}. Because of the shallow density slope, the mass accretion rate during the core-collapse is higher than the other models, as shown in Fig.~\ref{Macc}. The high mass accretion rate leads to a massive PNS. As shown in Fig.~\ref{PNS}, the PNS barynic mass in this model exceeds $2.3M_\odot$ at the end of the simulation and is still growing with the mass accretion rate $\dot M\sim2M_\odot$\,s$^{-1}$. Although our simulations cannot follow the BH formation, the PNS will finally collapse into a BH.

Because of the high mass accretion rate, the neutrino luminosity and mean energy are also higher than the other models (see Fig.~\ref{Lnu}). However, as shown in Fig.~\ref{HK}, the neutrino event number from this event is lower than expected from its compactness parameter. This is because the neutrino emission is shut down by the BH formation. Since neutrinos are not significantly emitted after the BH formation, the stalled shock will not be revived and the star will end up with a failed explosion.

\section{Comparison with semi-analytic models}
\label{appen1}
       \begin{figure}
        \centering
        \includegraphics[width=\hsize]{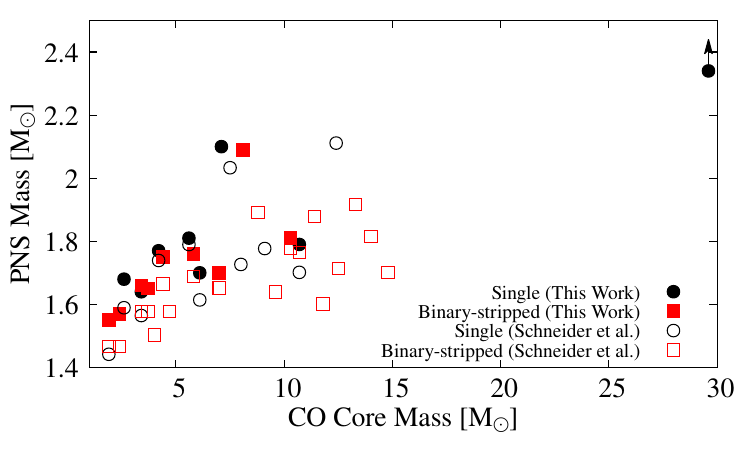}
        \includegraphics[width=\hsize]{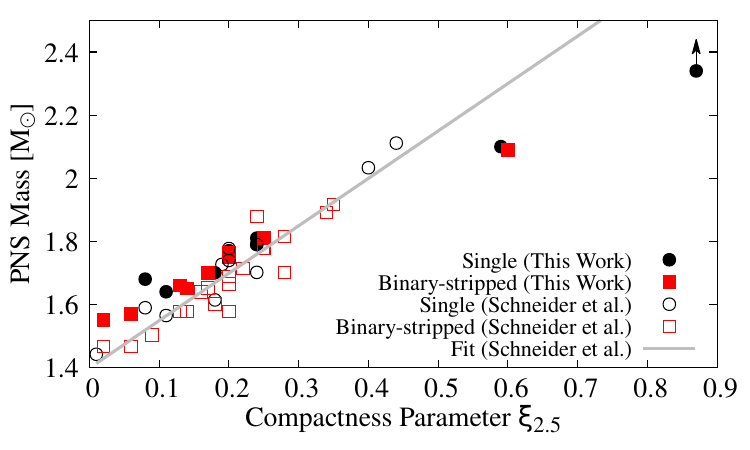}
        \caption{The baryonic PNS mass as a function of (top) the CO core mass and (bottom) the compactness parameter. The results of the semi-analytic models tabulated in \citet{2023ApJ...950L...9S} for single and Case B stripped stars are also shown. The line indicates the fitting formula from Eq.~(\ref{fita2}). The arrow indicates a model without the shock revival. BH-forming cases in the semi-analytic models are not shown.}
        \label{semian}%
    \end{figure}

In this study, we used progenitor models developed in \citet{2021A&A...645A...5S} to perform neutrino-radiation hydrodynamic simulations. In addition to the stellar evolution calculations, \citet{2021A&A...645A...5S} adopted the semi-analytic prescription \citep{2016MNRAS.460..742M} to discuss the outcome of core-collapse events of the single and binary-stripped stars. In this Appendix, we compare the results of our simulations and the semi-analytic models.

Since the diagnostic explosion energy is not saturated in our models, it may be difficult to compare the explosion energy directly. Instead,  we compare the baryonic PNS mass, which is saturated in all models except for the ones with high compactness parameters of $\xi_{2.5}\sim0.6$. Figure \ref{semian} shows the PNS mass as a function of the CO core mass and $\xi_{2.5}$. Since  \citet{2023ApJ...950L...9S}  tabulates only the gravitational mass $M_\mathrm{PNS}^\mathrm{g}$, we employ an empirical formula \citep{1989ApJ...340..426L,2001ApJ...550..426L}
\begin{eqnarray}
    \frac{M_\mathrm{PNS}}{M_\odot}=\frac{M_\mathrm{PNS}^\mathrm{g}}{M_\odot}+0.084\left(\frac{M_\mathrm{PNS}^\mathrm{g}}{M_\odot}\right)^2,
\end{eqnarray}
to obtain the baryonic mass. The figure shows that the semi-analytic models qualitatively agree with our simulations. The PNS mass increases as a function of $M_\mathrm{CO}$ and $\xi_{2.5}$, and the dispersion is larger if $M_\mathrm{CO}$ is treated as the independent parameter. The $M_\mathrm{PNS}$--$\xi_{2.5}$ relation in \citet{2023ApJ...950L...9S} can be linearly fitted as
\begin{eqnarray}
    \frac{M_\mathrm{PNS}}{M_\odot}&\approx&1.50\xi_{2.5}+1.40 \label{fita2}
\end{eqnarray}
for both single and Case B stars. It is notable that the PNS mass for the semi-analytic models is systematically smaller than the simulations by $\sim0.1M_\odot$. This result would be useful to estimate uncertainties in the semi-analytic prescription.
\end{appendix}

\end{document}